\documentclass[10pt, conference, letterpaper]{IEEEtran}

\IEEEoverridecommandlockouts

\usepackage{algorithm}
\usepackage{algorithmic}
\usepackage{subcaption}
\usepackage{caption}
\usepackage{float}
\usepackage{enumitem}
\usepackage{balance}
\usepackage{cite}
\usepackage{amsmath,amssymb,amsfonts}
\usepackage{bbm}
\usepackage{bm}
\usepackage{url}
\usepackage{amsthm}
\usepackage{graphicx}
\usepackage{xcolor}
\usepackage{stfloats}

\makeatletter%
\if@twocolumn%
\else%
\fi%
\makeatother%

\allowdisplaybreaks

\def\log{{\rm{log}}}
\def\min{{\rm{min}}}

\def\diag{{\rm{diag}}}

\newcommand{\R}{\mathbb{R}}
\newcommand{\C}{\mathbb{C}}
\newcommand{\E}{\mathbb{E}}
\newcommand{\V}{\mathcal{V}}
\newcommand{\U}{\mathcal{U}}
\newcommand{\Eset}{\mathcal{E}}
\newcommand{\N}{\mathcal{N}}
\newcommand{\G}{\mathcal{G}}
\newcommand{\A}{\mathcal{A}}
\newcommand{\Rset}{\mathcal{R}}
\newcommand{\Iset}{\mathcal{I}}

\newcommand{\Dcal}{\mathcal{D}}
\newcommand{\Fcal}{\mathcal{F}}

\newcommand{\tr}{\mathrm{tr}}
\newcommand{\CN}{\mathcal{CN}}

\newtheorem{assumption}{Assumption}
\newtheorem{lemma}{Lemma}
\newtheorem{theorem}{Theorem}

\newtheorem{remark}{Remark}

\usepackage{balance}

\begin{document}

\title{Learning-Aware Rate Splitting for Decentralized Federated Learning over Wireless Graphs\vspace{-0.12in}}

\author{Mehdi~Karbalayghareh, David~J.~Love, and Christopher~G.~Brinton\\
Elmore Family School of ECE, Purdue University\\
Email: \{mkarbala, djlove, cgb\}@purdue.edu\vspace{-0.18in}}

\maketitle

\begin{abstract}
Wireless decentralized federated learning (DFL) is fundamentally limited by heterogeneous neighborhood links. Multicast is throttled by the weakest receiver, while private-only transmission leaves weak neighbors with stale model coordinates and undermines consensus formation. In this work, we develop a learning-aware rate splitting framework for DFL in which each device sends a common coordinate set to all scheduled neighbors and private refinements to selected receivers. A rotating common-stream reservation guarantees bounded coordinate staleness under regular scheduling, while the private streams target the remaining stale coordinates according to learning and mixing importance. Robust rates determine the delivered coordinate counts, and reversible mixing weights satisfy detailed balance with respect to the data weights, preserving the data-weighted network average. We derive the link priorities from the marginal reduction in communication error and establish a convergence bound that isolates optimization, quantization, and staleness effects. The analysis yields an explicit stability condition coupling the residual missing fraction, refresh interval, and graph spectral gap. Numerical experiments verify that our scheme obtains significant improvements in the learning-efficiency tradeoff.
\end{abstract}


\section{Introduction}
\label{sec:introduction}

Federated learning (FL) enables edge devices to train a shared model without exchanging raw data~\cite{Li2020FLSurvey,Kairouz2021AdvancesFL,Lim_ComSurvey2020, Latif-CommSurvey2021-FL, Nguyen_JSAC2021,Mehdi_jsait26_coherence}. Standard FL designs rely on a parameter server that broadcasts a global model and aggregates local updates, which suits deployments with a reliable infrastructure node, but not the growing body of fully distributed systems such as device-to-device (D2D) networks, unmanned aerial vehicle (UAV) swarms, and distributed sensing platforms~\cite{Savazzi-CommMag2021-DFL,Wang-TNSE2021-DFLUAV}. These settings call for decentralized FL (DFL), where devices still maintain their own models and perform local stochastic optimization, but aggregate instead by exchanging model information over the network graph for distributed average consensus~\cite{Martinez-Survey2023-DFL,Lim-DEI2022,Yuan-IoT2024-SurveyDFL}. 

The implementation of DFL over wireless channels is challenging because a device must transmit its post-local-update model to multiple neighbors under heterogeneous link conditions, with errors directly impacting neighbor mixing and accumulating over rounds~\cite{Li-TCOM2024-ImperfectDFL,Ye2022UnreliableDFL,lian2017dpsgd,koloskova2020unified}. Differences in mobility, scattering, fading, interference, coherence blocks, and channel state information (CSI) quality lead to link-dependent CSI freshness, pilot overhead, and reliable payload budgets within the same peer-exchange interval~\cite{Mehdi_jsait26_coherence,Mehdi_TWC24_CoherenceDis}. Consequently, only a subset of model coordinates may be reliably delivered to all scheduled neighbors, while the remaining receiver-specific coordinates become missing or stale, which increases reconstruction error and network disagreement. 

In this paper, we consider \textit{rate splitting} as a backbone for improving efficiency in DFL. Rate splitting multiple access (RSMA) is a well-established physical-layer technique for multi-antenna channels, dividing a transmission into a \textit{common stream} decoded by all receivers and \textit{private streams} decoded individually, which provides robustness under heterogeneous channels and imperfect CSI~\cite{Mao2022RSMASurvey,Clerckx-CommMag2016-RS,Joudeh2016RobustRS,Clerckx-JSAC2023}. Our idea is that the transmitted post-local-update model in DFL can be separated into a common component, decoded by every scheduled neighbor, and receiver-specific private components, containing the parameters that would otherwise remain unavailable. The common and private streams are additively superposed over the same time-frequency resource. At the receiver side, each device first decodes the common stream and then recovers its intended private refinement. In this manner, the common stream exploits the portion of the model that is simultaneously useful to all neighbors, while the private layers handle receiver-specific missing coordinates (which is non-uniform across devices due to heterogeneous fading dynamics), without assigning a separate orthogonal block to each device.

\subsection{Related Work}
Consensus-based optimization over graphs originated from distributed subgradient methods~\cite{nedic2009subgradient} and averaging theory~\cite{xiao2004averaging,boyd2006gossip}, and was extended to machine/deep learning through decentralized parallel stochastic gradient descent (SGD)~\cite{lian2017dpsgd}. Subsequent works established convergence under changing topologies, local updates, compressed communication, and domain generalization~\cite{Koloskova2019Compressed,koloskova2020unified,koloskova2020compression,stich2019local,Zehtabi-INFOCOM26-DFL}. The related semi-decentralized FL architecture combines inner-loop DFL with outer-loop global aggregations, and has employed hierarchical gradient tracking to mitigate drift under data heterogeneity~\cite{PoChen-JSAC21-SemiDFL, Chen-INFOCOM2024-}. These methods generally treat the mixing matrix as a prescribed average-preserving operator, while directed graphs are commonly handled using push-sum~\cite{nedic2015directed}. In contrast, we construct reliability-aware reciprocal weights from realized wireless receptions and enforce detailed balance with respect to the data weights.

Wireless DFL has been studied under link impairments such as fading, packet loss, and imperfect CSI~\cite{Xing2020WirelessDFL,Sato2021RateAdapted,Shi2021OTADFL,Ye2022UnreliableDFL,Li-TCOM2024-ImperfectDFL, Sha2026PartialMessage}. Coherence heterogeneity arising from mismatched link dynamics has also been studied in centralized (server-based) FL~\cite{Mehdi_jsait26_coherence,Mehdi_infocom26_coherence}. Among these,~\cite{Ye2022UnreliableDFL} handled partially received packets and reliability-aware mixing, and~\cite{Sha2026PartialMessage} exchanged selected coordinate subsets to reduce communication overhead; both correct for missing information after reception rather than controlling what each neighbor receives as in our scheme.

Rate splitting has also been studied in the context of conventional centralized FL (assisted by a server), e.g.,~\cite{Fuhrling2023RSMAFL}. In these settings, factors such as coherence- and CSI-induced unequal payload budgets, common/private peer-to-peer model delivery, receiver-specific coordinate repair, bounded coordinate refresh, and data-weighted average-preserving mixing that we consider for DFL are either less important or irrelevant.

\subsection{Summary of Contributions}
\begin{itemize}[leftmargin=*]
    \item We offer a fresh perspective on formulating wireless DFL over directed device graphs with partial, stale neighbor-model reception under a deterministic, robust-rate physical layer (Sec.~\ref{sec:system-model}). In our scheme, the channel sets how much of a model arrives and the source resolution sets how accurately each coordinate is represented.
    \item We propose a novel learning-aware rate splitting mechanism in which common streams preserve consensus and private streams carry neighbor-specific refinements, with priorities derived from the subsequent convergence bound (Sec.~\ref{sec:rs-dfl}). We design detailed-balance mixing weights that keep the data-weighted network average invariant, turning the usual contraction assumption into a property of the protocol.
    \item We derive an informative convergence bound for our methodology with corresponding stability conditions (Sec.~\ref{sec:convergence}). Our analysis reveals the unique effects of quantization, residual missing coordinates, refresh delay, and graph connectivity on training performance.
    \item Subsequent numerical experiments demonstrate that the proposed scheme achieves the highest accuracy among practical baselines and remains closest to Ideal DFL under different common/private coordinate splits. On CIFAR-10, it reduces the number of channel uses required to reach $65\%$ accuracy by $31.7\%$ and $48.4\%$ relative to time-sharing under the $70/30$ and $50/50$ splits, respectively (Sec.~\ref{sec:numerics}).
\end{itemize}


\section{System Model}
\label{sec:system-model}
\begin{figure}[t]
    \centering
    \includegraphics[page=2,width=0.8\linewidth]{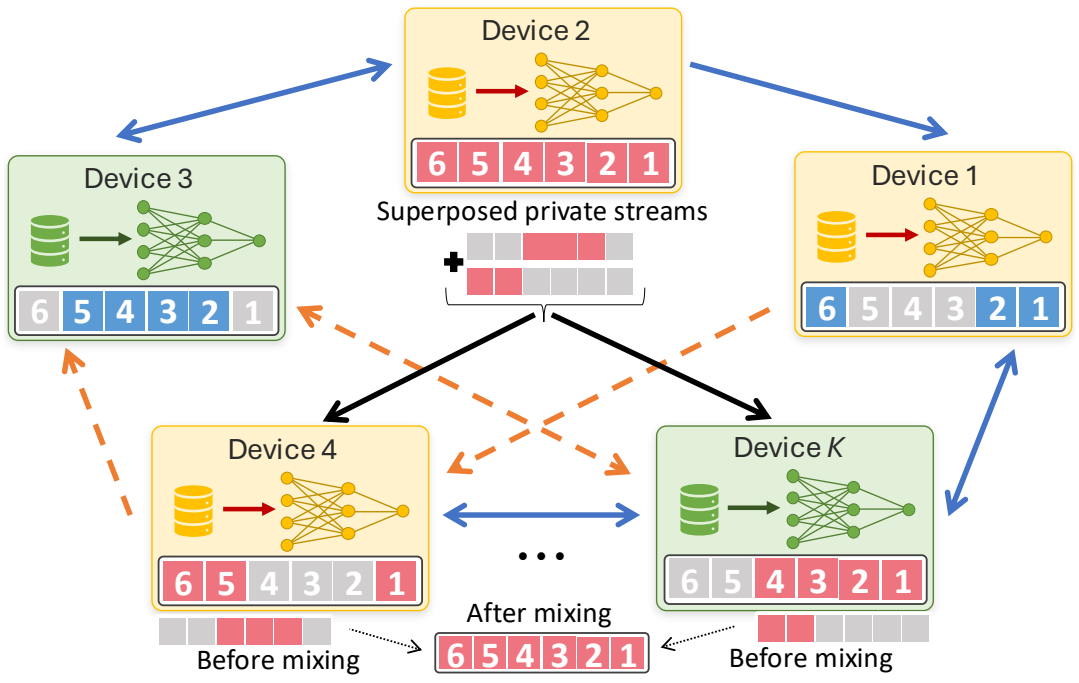}
    \caption{Wireless DFL scenario under heterogeneous link conditions. Green and yellow represent static vs. dynamic devices, while blue and orange lines denote strong vs. weak wireless links. Black arrows denote the active links. Due to mismatched link dynamics, each device may receive/update only a subset of the neighboring model coordinates. Red squares represent fresh/updated coordinates, whereas blue/gray denotes stale/missing coordinates. \vspace{-0.2in}}
    \label{fig:scenario}
\end{figure}

We consider a DFL system deployed over a wireless D2D network, depicted in Fig.~\ref{fig:scenario}. The system has no PS. 
The wireless links are heterogeneous, so different device pairs may have different channel qualities, coherence times or/and bandwidths, and decoding reliabilities.

\subsection{Decentralized Learning Model}
Let $\G=(\V,\Eset)$ denote the directed communication graph, where $\V=\{1,\ldots,K\}$ is the set of devices and $\Eset\subseteq\V\times\V$ is the set of directed wireless links. A directed edge $(j,k)\in\Eset$ means that device~$j$ can send model information to device~$k$. The outgoing and incoming neighborhoods of device~$k$ are respectively defined as $\N_k^{\rm out} \triangleq \{\ell:(k,\ell)\in\Eset\}$ and $\N_k^{\rm in}  \triangleq \{j:(j,k)\in\Eset\}$.
If the graph is undirected, then $(j,k)\in\Eset$ implies $(k,j)\in\Eset$.

Each device~$k$ has a local dataset $\mathcal{B}_k$ with cardinality $B_k=|\mathcal{B}_k|$. Let $\bar B\triangleq\sum_{k=1}^{K}B_k$ and $p_k\triangleq B_k/\bar B$. For a $d$-dimensional model vector $\bm\theta\in\R^d$, the local empirical loss at device~$k$ is $F_k(\bm\theta) \triangleq \frac{1}{B_k}\sum_{\xi\in\mathcal{B}_k} f(\bm\theta;\xi)$, where $f(\bm\theta;\xi)$ is the sample-wise loss. The global objective used for analysis is
\begin{align}
    F(\bm\theta)
    \triangleq
    \sum_{k=1}^{K}p_kF_k(\bm\theta).
    \label{eq:global-objective}
\end{align}
This objective does not imply that a global model is stored or broadcast. In DFL, each device maintains its own local model $\bm\theta_k^{(t)}\in\R^d$ at communication round~$t$. All devices start from a common initialization,
$\boldsymbol{\theta}_k^{(0)}=\boldsymbol{\theta}^{(0)}$ for all
$k\in\mathcal V$. At each round~$t$, device~$k$ initializes its
local training from its current model,
$\boldsymbol{\theta}_{k,0}^{(t)}=\boldsymbol{\theta}_k^{(t)}$,
and performs $\tau$ local SGD steps
\begin{align}
    \bm\theta_{k,i+1}^{(t)} = \bm\theta_{k,i}^{(t)} -\eta \nabla F_k\big(\bm\theta_{k,i}^{(t)};\beta_{k,i}^{(t)}\big), \quad i=0,\ldots,\tau-1,
    \label{eq:local-sgd}
\end{align}
where $\eta$ is the local learning rate and $\beta_{k,i}^{(t)}\subseteq\mathcal{B}_k$ is a mini-batch. The post-local-update model is $\bm\psi_k^{(t)}\triangleq\bm\theta_{k,\tau}^{(t)}$. After local training, devices exchange their post-local-update models with scheduled graph neighbors and then perform decentralized mixing.

\subsection{Wireless Link Model and Local Scheduling}
The wireless channel is defined per directed link. Device~$j$ transmits with $M_j$ antennas and receives on a single antenna, so each directed link is a multiple-input single-output (MISO) channel. Communication occurs over an orthogonal frequency-division multiplexing (OFDM) resource grid with $N_s$ symbols (time slots) and $N_f$ active subcarriers per peer-exchange phase. Let
\begin{align}
    \mathcal{Q}\triangleq\{(n,m):1\leq n\leq N_s,\,1\leq m\leq N_f\}
\end{align}
be the time-frequency resource grid. At round~$t$, the active transmitter set is $\A_t\subseteq\V$. We assume a conflict-free peer-exchange schedule, under which active transmitters are assigned orthogonal resources, or are separated enough that inter-transmitter interference can be neglected. The channel from transmitter~$j$ to receiver~$k$ on resource $(n,m)$ at round~$t$ is $\bm h_{j,k}[n,m;t]\in\C^{M_j}$. The received signal is
\begin{align}
    y_{j,k}[n,m;t] = \bm h_{j,k}^{H}[n,m;t]\bm x_j[n,m;t] + w_{k},
    \label{eq:rx-signal}
\end{align}
where $\bm x_j[n,m;t]\in\C^{M_j}$ is the transmit vector and $w_{k}\sim\CN(0,\sigma_w^2)$ is the receiver AWGN.

Each link $(j,k)$ follows a block-fading model. The channel stays constant over a coherence block of size $L_{t,j,k}\times L_{f,j,k}$, where $L_{t,j,k}$ and $L_{f,j,k}$ are the coherence time and coherence bandwidth. These parameters differ across links because of mobility and scattering environments.

For each active transmitter~$j$, the scheduled receiver set at round~$t$ is $\U_j(t)\subseteq\N_j^{\rm out}$. Device~$j$ sends model information only to scheduled graph neighbors in $\U_j(t)$, not to all devices in the network. We partition $\U_j(t)$ into long- and short-coherence receivers\footnote{Also known as static and dynamic devices, respectively. Static devices have stable channels, while dynamic devices have fast-varying channels, requiring more channel estimation resources.} as
\begin{align}
    \U_j(t)=\U_j^{S}(t)\cup\U_j^{D}(t),
    \label{eq:coherence-partition}
\end{align}
where $\U_j^{S}(t)$ contains receivers whose CSI is reliable over the current peer-exchange phase, and $\U_j^{D}(t)$ contains receivers that require fresh pilot symbols. If $\U_j^{D}(t)\neq\emptyset$, the bottleneck coherence dimensions for transmitter $j$ are
\begin{align}
\begin{cases}
    L_{t,j}^{s}(t)&\triangleq\min_{k\in\U_j^{D}(t)}L_{t,j,k}\\
    L_{f,j}^{s}(t)&\triangleq\min_{k\in\U_j^{D}(t)}L_{f,j,k}
\end{cases}.
    \label{eq:bottleneck-coherence}
\end{align}
These determine how often pilots must be repeated across the allocated grid (see the pilot overhead in Section~\ref{ssec:power-alloc}). The average power constraint at transmitter~$j$ is
\begin{align}
    \frac{1}{N_sN_f}
    \sum_{(n,m)\in\mathcal{Q}}
    \E\big[\|\bm x_j[n,m;t]\|_2^2\big]
    \leq \rho_j.
    \label{eq:average-power}
\end{align}

\subsection{Quantized Partial Neighbor-Model Reception}
\label{ssec:partial-reception}
Model coordinates are carried by a channel code running at a rate the link can support. Each transmitted coordinate uses $b$ bits through an unbiased dithered quantizer $\mathcal{Q}_b(\cdot)$~\cite{Alistarh2017QSGD}. For any scalar $x$ within the prescribed quantization range,
\begin{align}
    \E[\mathcal{Q}_b(x)]=x,\qquad \E\big|\mathcal{Q}_b(x)-x\big|^2\leq\sigma_Q^2\triangleq c_Q2^{-2b},
    \label{eq:quantizer}
\end{align}
where $c_{Q}$ is determined by the fixed quantization range. Thus, $\sigma_Q^2$ is a fixed design constant and does not depend on the communication round, link signal-to-interference-plus-noise ratio (SINR), or channel estimation error.\footnote{Adaptive quantization ranges based on the model dynamic range or update magnitude may further reduce the quantization error, but their design is outside the scope of this paper. Thus, $\sigma_Q^2$ in~\eqref{eq:quantizer} is an upper bound for quantization error.} 


Transmitter~$j$ selects rates $R_{j,c}^{(t)}$ and $\{R_{j,k}^{p,(t)}\}$ that are achievable against a conservative SINR built from the CSI it actually holds, as specified in~\eqref{eq:common-sinr} and \eqref{eq:private-sinr}. Under those rates every scheduled receiver decodes, so delivery is deterministic and no outage indicators are needed. Partial reception is described by a diagonal binary mask
\begin{align}
    \bm D_{j,k}^{(t)}
    \triangleq \diag\big(d_{j,k,1}^{(t)},\ldots,d_{j,k,d}^{(t)}\big) =\bm D_{j,c}^{(t)}+\bm D_{j,k}^{p,(t)},
    \label{eq:partial-mask}
\end{align}
where $\bm D_{j,c}^{(t)}$ and $\bm D_{j,k}^{p,(t)}$ are the common and private coordinate indicators of Section~\ref{sec:rs-dfl} and the two index sets are disjoint by construction. The received model fraction is
\begin{align}
    q_{j,k}^{(t)}
    \triangleq
    \frac{1}{d}\tr\big(\bm D_{j,k}^{(t)}\big)
    =\frac{|\Iset_{j,c}^{(t)}|+|\Iset_{j,k}^{p,(t)}|}{d}.
    \label{eq:received-fraction}
\end{align}

Let $\zeta_{j,k,i}(t)\triangleq\max\{t'\leq t: d_{j,k,i}^{(t')}=1\}$ be the last round in which coordinate $i$ reached device~$k$. Device~$k$ rebuilds its copy of device~$j$'s model as
\begin{align}
    \widehat{\psi}_{j\rightarrow k,i}^{(t)}
    =
    \begin{cases}
    \mathcal{Q}_b\big(\psi_{j,i}^{(t)}\big), & d_{j,k,i}^{(t)}=1,\\[2pt]
    \widehat{\psi}_{j\rightarrow k,i}^{(\zeta_{j,k,i}(t))}, & d_{j,k,i}^{(t)}=0,
    \end{cases}
    \label{eq:coordinate-reconstruction}
\end{align}
starting from $\theta_{k,i}^{(t)}$ if coordinate $i$ has never arrived. The reconstruction error is
\begin{align}
    \bm r_{j,k}^{(t)} \triangleq \bm\psi_j^{(t)}-\widehat{\bm\psi}_{j\rightarrow k}^{(t)}.
    \label{eq:reconstruction-error}
\end{align}
On received coordinates this is quantization noise of variance at most $\sigma_Q^2$. On missing coordinates it is the drift of the model since the last delivery, plus the quantization noise frozen into the stored copy. 

\begin{remark}
A rate-based physical layer and a per-coordinate SINR distortion cannot both be used. Under a channel code operating below the robust rate, a delivered coordinate carries no residual channel noise, so the SINR should enter through which coordinates are delivered and not through the accuracy of those that are. Likewise, once CSI error is absorbed into a worst-case noise term as in \eqref{eq:common-sinr}, the resulting rate is achievable and there is no remaining outage event to model.
\end{remark}

\subsection{Decentralized Mixing}
\label{ssec:mixing-setup}
Let $\Rset_k(t)\triangleq\{j\in\A_t: k\in\U_j(t)\}$ be the set of neighbors that transmit to device~$k$ in round~$t$. Device~$k$ updates its local model by
\begin{align}
    \bm\theta_k^{(t+1)} =
    w_{k,k}^{(t)}\bm\psi_k^{(t)} + \sum_{j\in\Rset_k(t)} w_{k,j}^{(t)} \widehat{\bm\psi}_{j\rightarrow k}^{(t)},
    \label{eq:dfl-mixing}
\end{align}
with $w_{k,j}^{(t)}\geq0$, $w_{k,j}^{(t)}=0 \,\, \forall j\notin\Rset_k(t)\cup\{k\}$, and $\sum_{j}w_{k,j}^{(t)}=1$.

The analysis uses the data-weighted network average
\begin{align}
    \bar{\bm\theta}^{(t)} \triangleq \sum_{k=1}^{K}p_k\bm\theta_k^{(t)},
    \label{eq:network-average}
\end{align}
which is the reference matched to the objective~\eqref{eq:global-objective}. For mixing to preserve this reference, we need
\begin{align}
    \bm p^\top W^{(t)}=\bm p^\top,
    \qquad
    W^{(t)}=[w_{k,j}^{(t)}].
    \label{eq:p-invariance}
\end{align}
Row-stochasticity alone does not give \eqref{eq:p-invariance}. Section~\ref{ssec:mixing} builds weights that satisfy detailed balance,
\begin{align}
    \varsigma_{jk}^{(t)}\triangleq p_kw_{k,j}^{(t)}=p_jw_{j,k}^{(t)}=\varsigma_{kj}^{(t)},
    \label{eq:detailed-balance}
\end{align}
which implies \eqref{eq:p-invariance}. The symmetric edge weight $\varsigma_{jk}^{(t)}$ is known to both endpoints, so transmitter $j$ can use it when it selects what to send. The disagreement among local models is
\begin{align}
    \Dcal^{(t)} \triangleq
    \sum_{k=1}^{K}p_k
    \big\|\bm\theta_k^{(t)}-\bar{\bm\theta}^{(t)}\big\|_2^2.
    \label{eq:disagreement}
\end{align}

\section{Learning-Aware Rate Splitting for DFL}
\label{sec:rs-dfl}
We now propose our learning-aware rate splitting scheme in which each active transmitter superposes a common stream intended for all scheduled neighbors with receiver-specific private streams carrying complementary model coordinates. This enables receiver-specific refinement over the same time-frequency resources (a subset of an OFDM block) without requiring separate orthogonal repair transmissions.


\subsection{Common and Private Model Components}
Consider active transmitter $j\in\A_t$ with scheduled receiver set $\U_j(t)$. Device~$j$ splits the coordinates of $\bm\psi_j^{(t)}$ into a common set $\Iset_{j,c}^{(t)}$ and disjoint private sets $\{\Iset_{j,k}^{p,(t)}:k\in\U_j(t)\}$, with $\Iset_{j,k}^{p,(t)}\cap\Iset_{j,c}^{(t)}=\emptyset$. The common component contains the coordinates transmitted over the coherence-aligned OFDM resources that are jointly supported by all scheduled receivers.
Due to mismatched mobility and coherence conditions, some coordinates may not be reliably delivered to every receiver through this common component. These complementary coordinates are therefore assigned to receiver-specific private components.

The resulting common and private model components are
\begin{align}
\begin{cases}
    \bm\psi_{j,c}^{(t)} \,\,\,\triangleq
    [\psi_{j,i}^{(t)}:i\in\Iset_{j,c}^{(t)}]\\
    \bm\psi_{j,k}^{p,(t)} \triangleq
    [\psi_{j,i}^{(t)}:i\in\Iset_{j,k}^{p,(t)}]
\end{cases}.
\end{align}
Let $m_{j,c}^{(t)} \triangleq |\Iset_{j,c}^{(t)}|$ and $m_{j,k}^{(t)} \triangleq |\Iset_{j,k}^{p,(t)}|$. The private components thus provide the coordinates that would otherwise remain missing at individual receivers because of the non-identical fading speeds and coherence conditions across the neighborhood\footnote{\textcolor{black}{The coexistence of static and dynamic devices (unequal coherence conditions) in wireless networks is a well-accepted fact. Recent work~\cite{Mehdi_jsait26_coherence} studied this setting in centralized FL with a server and presented an efficient CSI acquisition technique across coherence blocks, which is beyond the scope of this paper and is therefore omitted for brevity.}}.

\subsection{Rate Splitting Signal Model}
For notational simplicity, we suppress the OFDM resource indices and write the signal over a single channel use. The transmit signal of device~$j$ is
\begin{align}
    \bm x_j^{(t)} = \bm p_{j,c}^{(t)}s_{j,c}^{(t)} + \sum_{k\in\U_j(t)}
    \bm p_{j,k}^{(t)}s_{j,k}^{(t)},
    \label{eq:rs-signal}
\end{align}
where $s_{j,c}^{(t)}$ is the common stream, and $s_{j,k}^{(t)}$ is the private stream for receiver~$k$. $\bm p_{j,c}^{(t)}$ and $\bm p_{j,k}^{(t)}$ are the beamformers for common and private streams, respectively. The streams satisfy $\E[|s_{j,c}^{(t)}|^2]=\E[|s_{j,k}^{(t)}|^2]=1$ and the power constraint is
\begin{align}
    \|\bm p_{j,c}^{(t)}\|_2^2 + \sum_{k\in\U_j(t)}\|\bm p_{j,k}^{(t)}\|_2^2
    \leq \rho_j.
    \label{eq:rs-power}
\end{align}
Given \eqref{eq:rx-signal}, receiver $k\in\U_j(t)$ observes
\begin{align}
    y_{j,k}^{(t)} = \bm h_{j,k}^{H}\bm p_{j,c}^{(t)}s_{j,c}^{(t)} + \sum_{\ell\in\U_j(t)}
    \bm h_{j,k}^{H}\bm p_{j,\ell}^{(t)}s_{j,\ell}^{(t)} + w_{j,k}^{(t)}.
    \label{eq:rs-received}
\end{align}

\subsection{Decoding with Robust Rates}
\label{ssec:decoding}
Each receiver first decodes the common stream while treating all private streams and the CSI error as noise (interference), then cancels it and decodes its own private stream. Cancellation uses the CSI estimate rather than the true channel, so a residual proportional to the common stream power remains; Section~\ref{ssec:power-alloc} carries this term explicitly. Let $\gamma^{c,(t)}_{j,k}$ and $\gamma^{p,(t)}_{j,k}$ denote the resulting SINRs. Therefore, the rates satisfy
\begin{align}
    &R_{j,c}^{(t)}
    \leq \min_{k\in\U_j(t)}
    \log_2\big(1+\gamma_{j,k}^{c,(t)}\big),
    \label{eq:common-rate}\\
    &R_{j,k}^{p,(t)} \leq \log_2\big(1+\gamma_{j,k}^{p,(t)}\big).
    \label{eq:private-rate}
\end{align}
Because \eqref{eq:common-rate} holds for every scheduled receiver, every $k\in\U_j(t)$ decodes the common stream, and \eqref{eq:private-rate} then gives its private stream. Delivery is therefore deterministic given the rates,\footnote{\textcolor{black}{We assume that the knowledge of coherence blocks is available at the transmitter at the time of signaling. Since devices already exchange information, these scalar coherence parameters can be shared among neighboring devices with \emph{negligible signaling overhead}.}} which is what makes the mask \eqref{eq:partial-mask} and the refresh guarantee of Lemma~\ref{lem:refresh} well defined.

Let $n_j^{(t)}$ be the number of channel uses assigned to transmitter~$j$ in round~$t$, given by \eqref{eq:payload-budget}. The coordinate budgets are
\begin{align}
    b\,m_{j,c}^{(t)}\leq n_j^{(t)}R_{j,c}^{(t)}, \qquad b\,m_{j,k}^{(t)}\leq n_j^{(t)}R_{j,k}^{p,(t)},
    \label{eq:budgets}
\end{align}
so that by \eqref{eq:received-fraction},
\begin{align}
    q_{j,k}^{(t)} = \min\left\{1,\
    \frac{n_j^{(t)}\big(R_{j,c}^{(t)}+R_{j,k}^{p,(t)}\big)}{bd}\right\}.
    \label{eq:rate-to-fraction}
\end{align}
This is the interface between the communication layer and the learning layer. The common rate adds to every scheduled receiver's fraction, while the private rate adds only to its own.

\begin{remark}
The common stream is not a global model. It is part of transmitter $j$'s own post-update model, aimed at the scheduled neighbors in $\U_j(t)$. The method stays fully decentralized.
\end{remark}

\subsection{Link Priorities and Coordinate Selection}
\label{ssec:priorities}
We take the link priority from the communication error term penalized in Theorem~\ref{thm:nonconvex}, rather than choosing it by hand. By Lemma~\ref{lem:reconstruction}, the aggregate error satisfies
\begin{align}
    \mathcal{E}_{\rm comm}^{(t)}
    \leq 2d\sigma_Q^2 +2\sum_{j\in\A_t}\sum_{k\in\U_j(t)}\varsigma_{jk}^{(t)}\beta_{j,k}^{(t)}A_{j,k}^{(t)},
    \label{eq:ecomm-explicit}
\end{align}
where
\begin{align}
    \beta_{j,k}^{(t)}
    \triangleq
    \frac{d-m_{j,c}^{(t)}-m_{j,k}^{(t)}}{d-m_{j,c}^{(t)}}
    =
    \frac{1-q_{j,k}^{(t)}}{1-m_{j,c}^{(t)}/d}
    \in[0,1]
    \label{eq:beta-def}
\end{align}
is the fraction of the non-common coordinates that receiver $k$ still misses, and $A_{j,k}^{(t)}$ is the age-weighted drift in \eqref{eq:A-definition}. Increasing either delivered coordinate budget reduces $\beta_{j,k}^{(t)}$, and $\beta_{j,k}^{(t)}=0$ exactly when the common and private streams together cover the entire model for receiver $k$.

For fixed $m_{j,c}^{(t)}$, $A_{j,k}^{(t)}$, and $\varsigma_{jk}^{(t)}$, the variable part of the upper bound in \eqref{eq:ecomm-explicit} is affine in $q_{j,k}^{(t)}$, and its marginal reduction is
\begin{align}
    -\frac{\partial}{\partial q_{j,k}^{(t)}}
    \left(
    2\varsigma_{jk}^{(t)}\beta_{j,k}^{(t)}A_{j,k}^{(t)}
    \right)
    =
    \frac{2\varsigma_{jk}^{(t)}A_{j,k}^{(t)}}{1-m_{j,c}^{(t)}/d}.
    \label{eq:ecomm-derivative}
\end{align}
Thus, for a fixed common budget, reducing the upper bound over the rate allocation is equivalent to maximizing a weighted delivered fraction. Let $\widehat{\varsigma}_{j,k}^{(t)}$ denote the most recently available value of the edge weight $\varsigma_{jk}$ before round $t$, initialized to the same fixed positive value at both endpoints before the first use of edge $(j,k)$. We define
\begin{align}
    \alpha_{j,k}^{(t)}
    \triangleq
    \widehat{\varsigma}_{j,k}^{(t)}A_{j,k}^{(t)}.
    \label{eq:alpha-derived}
\end{align}
The available weight is used because $\varsigma_{jk}^{(t)}$ is formed only after reception; the resulting information lag is controlled by \eqref{eq:weight-regularity}. By \eqref{eq:A-definition}, $A_{j,k}^{(t)}$ increases with the largest coordinate age $a_{j,k}^{\max}(t)$ and the recent displacement of $\bm\psi_j$. The local-update size $\phi_j^{(t)}\triangleq\|\bm\psi_j^{(t)}-\bm\theta_j^{(t)}\|_2^2$ provides an online proxy for this displacement, which gives the interpretable priority
\begin{align}
    \alpha_{j,k}^{(t)}
    \propto
    \widehat{\varsigma}_{j,k}^{(t)}
    a_{j,k}^{\max}(t)\phi_j^{(t)}.
    \label{eq:alpha-interpretable}
\end{align}
Since $\widehat{\varsigma}_{j,k}^{(t)}$ is a previously realized detailed-balance weight, the priority favors links carrying larger mixing weights and, among them, receivers holding stale coordinates.

Because \eqref{eq:ecomm-explicit} contains a separate $\beta_{j,k}^{(t)}$ for every scheduled receiver, a private stream intended for any receiver reduces the bound, not only a private stream intended for the worst-served receiver. This motivates the per-link coordinate-selection guarantee below.

\paragraph{Coordinate scores}
Define the staleness-weighted coordinate displacement
\begin{align}
    g_{j,k,i}^{(t)}
    \triangleq
    \big(t-\zeta_{j,k,i}(t)\big)
    \sum_{s=\zeta_{j,k,i}(t)+1}^{t}
    \big|\psi_{j,i}^{(s)}-\psi_{j,i}^{(s-1)}\big|^2,
    \label{eq:coordinate-drift-score}
\end{align}
which transmitter $j$ computes from its iterate history and the per-link acknowledgements. The aggregate common and private scores are
\begin{align}
    \Gamma_{j,i}^{c,(t)}
    &=
    \sum_{k\in\U_j(t)}
    \widehat{\varsigma}_{j,k}^{(t)}
    g_{j,k,i}^{(t)},
    \label{eq:common-score}\\
    \Gamma_{j,k,i}^{p,(t)}
    &=
    \widehat{\varsigma}_{j,k}^{(t)}
    g_{j,k,i}^{(t)}.
    \label{eq:private-score}
\end{align}

\paragraph{Rotating reservation}
Partition the $d$ coordinates into $B_c$ consecutive blocks $\mathcal{P}_1,\ldots,\mathcal{P}_{B_c}$, each of size at most $r_j\triangleq\lceil d/B_c\rceil$. For each edge $(j,k)$, let $n_{j,k}(t)\triangleq\big|\{s<t:j\in\A_s,\ k\in\U_j(s)\}\big|$ denote the number of previous rounds in which device~$j$ was active and device~$k$ was scheduled. Define
\begin{align}
    \pi_{j,k}(t)
    \triangleq
    \big(n_{j,k}(t)\bmod B_c\big)+1
    \label{eq:phase}
\end{align}
to be the block that receiver~$k$ is due next. Before any score-based selection, transmitter~$j$ reserves
\begin{align}
    \Iset_j^{\rm rot}(t)
    \triangleq
    \bigcup_{k\in\U_j(t)}
    \mathcal{P}_{\pi_{j,k}(t)},
    \quad
    \big|\Iset_j^{\rm rot}(t)\big|
    \leq
    R_j
    \triangleq
    \min\{d,\bar u_jr_j\},
    \label{eq:reservation}
\end{align}
where $\bar u_j\triangleq\max_t|\U_j(t)|$. Each scheduled receiver advances its own phase after every contact, independently of the phases of the other receivers sharing the transmission.

A single pointer advanced once per active transmission would not suffice. Receiver $k$ may be present in only a subset of device~$j$'s transmissions, and if this subset is periodic with a period commensurate with $B_c$, the receiver may repeatedly observe only a fixed subset of the blocks. Indexing the phase by the per-edge contact count in \eqref{eq:phase} removes this aliasing. The reservation consumes part of the common budget and therefore leaves fewer coordinates for score-based common selection. When all receivers share the same contact history, e.g., when $\U_j(t)=\N_j^{\rm out}$ whenever $j$ is active, the reservation contains only one block and the bound in \eqref{eq:reservation} tightens to $r_j$.

\paragraph{Two-stage greedy}
For a feasible common budget satisfying $m_{j,c}^{(t)}\geq|\Iset_j^{\rm rot}(t)|$, device~$j$ fills the remaining common budget with the $m_{j,c}^{(t)}-|\Iset_j^{\rm rot}(t)|$ largest values of $\Gamma_{j,i}^{c,(t)}$ over $i\notin\Iset_j^{\rm rot}(t)$ and fills each private set with the $m_{j,k}^{(t)}$ largest values of $\Gamma_{j,k,i}^{p,(t)}$ over $i\notin\Iset_{j,c}^{(t)}$. Since $\widehat{\varsigma}_{j,k}^{(t)}$ is positive and does not depend on $i$, ranking by $\Gamma_{j,k,\cdot}^{p,(t)}$ is equivalent to ranking by $g_{j,k,\cdot}^{(t)}$.

The common stage alone does not provide a per-link guarantee because it ranks coordinates using an aggregate score over the scheduled neighborhood. However, conditioned on the selected common set, the private stage ranks the remaining coordinates separately for each receiver, which yields the following per-link bound.

\begin{lemma}[Selection consistency]
\label{lem:selection}
Fix $j\in\A_t$ and the budgets $m_{j,c}^{(t)},\{m_{j,k}^{(t)}\}$. Under the reservation \eqref{eq:reservation} and the two-stage greedy above, for every $k\in\U_j(t)$,
\begin{align}
    \sum_{i\notin\Iset_{j,c}^{(t)}\cup\Iset_{j,k}^{p,(t)}}\!\!\!\!\! g_{j,k,i}^{(t)} \ \leq\
    \beta_{j,k}^{(t)}\sum_{i=1}^{d}g_{j,k,i}^{(t)},
    \label{eq:selection-bound}
\end{align}
with $\beta_{j,k}^{(t)}\in[0,1]$ given by \eqref{eq:beta-def}. Moreover, among all admissible common sets of size $m_{j,c}^{(t)}$ containing the rotating reservation, the common stage minimizes the aggregate weighted stale coordinate error. Given the selected common set, each private stage minimizes the corresponding receiver-side stale-coordinate error among all private sets of size $m_{j,k}^{(t)}$.
\end{lemma}

\begin{proof}[Proof sketch]
Conditioned on $\Iset_{j,c}^{(t)}$, the private stage selects the
$m_{j,k}^{(t)}$ largest values of $g_{j,k,i}^{(t)}$ among the
$d-m_{j,c}^{(t)}$ remaining coordinates. Hence, the missing set
contains the smallest
$d-m_{j,c}^{(t)}-m_{j,k}^{(t)}$ values, yielding
\begin{align}
    \sum_{i\notin\Iset_{j,c}^{(t)}\cup\Iset_{j,k}^{p,(t)}}
    g_{j,k,i}^{(t)}
    \leq
    \frac{d-m_{j,c}^{(t)}-m_{j,k}^{(t)}}
    {d-m_{j,c}^{(t)}}
    \sum_{i=1}^{d}g_{j,k,i}^{(t)}.
\end{align}
The common- and private-stage optimality claims follow directly from selecting the largest corresponding scores.
\end{proof}

The private stage is what supplies \eqref{eq:selection-bound}, ranking the coordinates left over after the common stage by exactly the quantity being bounded, so the missing set inherits a below-average share of the stale error. The common stage is not needed for \eqref{eq:selection-bound} and is instead justified by \eqref{eq:common-score}, which minimizes the $\varsigma$-weighted total over the neighborhood at fixed common budget. Random coordinate selection satisfies \eqref{eq:selection-bound} only in expectation, which is where the proposed scheme separates from it.

\begin{lemma}[Refresh guarantee]
\label{lem:refresh}
Suppose Assumption~\ref{as:schedule} holds, the rotating reservation satisfies $\Iset_j^{\rm rot}(t)\subseteq\Iset_{j,c}^{(t)}$, and the common rate satisfies
\begin{align}
    n_j^{(t)}R_{j,c}^{(t)} \geq bR_j,
    \qquad \text{for every } j\in\A_t.
    \label{eq:refresh-constraint}
\end{align}
Then $t-\zeta_{j,k,i}(t)\leq B\triangleq HB_c$ for every coordinate $i$, every edge $(j,k)\in\Eset$, and every round $t$.
\end{lemma}

\begin{proof}[Proof sketch]
For each edge $(j,k)$, the phase $\pi_{j,k}(t)$ is indexed by its contact count and therefore cycles through all $B_c$ coordinate blocks within $B_c$ contacts. Since $\Iset_j^{\rm rot}(t)\subseteq\Iset_{j,c}^{(t)}$ and \eqref{eq:refresh-constraint} provides sufficient common-stream capacity, every scheduled receiver decodes the common stream and receives its due block. Assumption~\ref{as:schedule} guarantees at least one contact every $H$ rounds, so every coordinate is refreshed within $HB_c$ rounds.
\end{proof}

Staleness is therefore a consequence of the protocol rather than an assumption on the channel, and it separates cleanly into a scheduling interval $H$ and a coordinate refresh interval $B_c$, both of which the designer sets.

\subsection{Power Allocation and Pilot Overhead}
\label{ssec:power-alloc}

A single set of $M_j$ orthogonal pilot symbols is heard by every scheduled receiver at once, so pilot cost does not scale with $|\U_j^{D}(t)|$. It scales with how many coherence blocks the allocated grid spans, since pilots must be repeated once per block. With the bottleneck dimensions \eqref{eq:bottleneck-coherence},
\begin{align}
    n_j^{(t)}=N_sN_f-M_jN_{{\rm cb},j}^{(t)},
    \quad N_{{\rm cb},j}^{(t)}=
    \left\lceil\frac{N_s}{L_{t,j}^{s}(t)}\right\rceil
    \left\lceil\frac{N_f}{L_{f,j}^{s}(t)}\right\rceil.
    \label{eq:payload-budget}
\end{align}
The resulting minimum mean-square error estimate satisfies $\bm h_{j,k}=\widehat{\bm h}_{j,k}+\widetilde{\bm h}_{j,k}$ with $\E[\widetilde{\bm h}_{j,k}\widetilde{\bm h}_{j,k}^{H}]=\sigma_{e,j,k}^2\bm I$~\cite{Hassibi2003HowMuch,Mehdi_TWC24_CoherenceDis} and
\begin{align}
    \sigma_{e,j,k}^2=\frac{\sigma_w^2}{\sigma_w^2+\rho_{{\rm p},j,k}},
    \label{eq:csit-error}
\end{align}
where $\rho_{{\rm p},j,k}$ is the received pilot power per channel use. Receivers in $\U_j^{S}(t)$ have $\sigma_{e,j,k}^2\approx0$; those in $\U_j^{D}(t)$ do not.

We use the following fixed unit-norm beamforming directions:
\begin{align}
    \bar{\bm p}_{j,c}^{(t)}\triangleq\frac{\sum_{k\in\U_j(t)}\alpha_{j,k}^{(t)}\widehat{\bm h}_{j,k}}{\big\|\sum_{k\in\U_j(t)}\alpha_{j,k}^{(t)}\widehat{\bm h}_{j,k}\big\|_2},
    \qquad \bar{\bm p}_{j,k}^{(t)} \triangleq \frac{\widehat{\bm h}_{j,k}}{\|\widehat{\bm h}_{j,k}\|_2}.
    \label{eq:beam-directions}
\end{align}
Let $\nu_{j,c}^{(t)},\nu_{j,k}^{(t)}$ be power fractions with $\nu_{j,c}^{(t)}+\sum_{k}\nu_{j,k}^{(t)}\leq1$. Treating the CSI error as Gaussian noise \cite{Hassibi2003HowMuch} gives the achievable SINRs
\begin{align}
    \gamma_{j,k}^{c,(t)}
    &= \frac{\nu_{j,c}^{(t)}\rho_j|\widehat{\bm h}_{j,k}^{H}\bar{\bm p}_{j,c}^{(t)}|^2} {\displaystyle\sum_{\ell\in\U_j(t)}\!\nu_{j,\ell}^{(t)}\rho_j|\widehat{\bm h}_{j,k}^{H}\bar{\bm p}_{j,\ell}^{(t)}|^2
    +\sigma_{e,j,k}^2\rho_j+\sigma_w^2},
    \label{eq:common-sinr}\\
    \gamma_{j,k}^{p,(t)}
    &= \frac{\nu_{j,k}^{(t)}\rho_j|\widehat{\bm h}_{j,k}^{H}\bar{\bm p}_{j,k}^{(t)}|^2}
    {\displaystyle\sum_{\substack{\ell\in\U_j(t)\\ \ell\neq k}}\!\!\nu_{j,\ell}^{(t)}\rho_j|\widehat{\bm h}_{j,k}^{H}\bar{\bm p}_{j,\ell}^{(t)}|^2
    +\sigma_{e,j,k}^2\rho_j+\sigma_w^2}.
    \label{eq:private-sinr}
\end{align}
The term $\sigma_{e,j,k}^2\rho_j$ in \eqref{eq:private-sinr} collects two contributions of equal origin: leakage from the private beams, of size $\sigma_{e,j,k}^2\rho_j(1-\nu_{j,c}^{(t)})$, and the residual left by cancelling the common stream with $\widehat{\bm h}_{j,k}$ instead of $\bm h_{j,k}$, of size $\sigma_{e,j,k}^2\nu_{j,c}^{(t)}\rho_j$. Their sum does not depend on the power split, which is what one expects since total leakage is set by total transmit power. Assuming perfect cancellation while allowing CSI error would drop the second contribution and overstate the private rate. 

The robust SINRs in~\eqref{eq:common-sinr} and \eqref{eq:private-sinr} determine the achievable common and private rates through~\eqref{eq:common-rate} and \eqref{eq:private-rate}, respectively, which in turn determine the coordinate budgets in~\eqref{eq:budgets}. Each active transmitter solves
\begin{subequations}
\label{eq:rs-optimization}
\begin{align}
    \max_{\bm\nu_j,R_{j,c},\{R_{j,k}^{p}\}}\ \
    &\Big(\!\sum_{k\in\U_j(t)}\!\!\alpha_{j,k}^{(t)}\Big)R_{j,c}^{(t)}
    +\!\!\sum_{k\in\U_j(t)}\!\!\alpha_{j,k}^{(t)}R_{j,k}^{p,(t)}
    \label{eq:obj}\\
    \text{s.t.}\ \
    &R_{j,c}^{(t)}\leq\log_2\big(1+\gamma_{j,k}^{c,(t)}\big),\ \forall k\in\U_j(t),\\
    &R_{j,k}^{p,(t)}\leq\log_2\big(1+\gamma_{j,k}^{p,(t)}\big),\ \forall k\in\U_j(t),\\
    &n_j^{(t)}R_{j,c}^{(t)}\geq b\,R_j,
    \label{eq:refresh-in-opt}\\ &\nu_{j,c}^{(t)}+\sum_{k\in\U_j(t)}\nu_{j,k}^{(t)}\leq1,\quad\bm\nu_j^{(t)}\geq\bm 0,
\end{align}
\end{subequations}
where $\bm{\nu}_j^{(t)}\triangleq
\big[\nu_{j,c}^{(t)},\{\nu_{j,k}^{(t)}\}_{k\in\mathcal U_j(t)}\big]^{\mathsf T}$,
and \eqref{eq:refresh-in-opt} is the refresh guarantee of Lemma~\ref{lem:refresh} rather than a tuning knob. The problem is nonconvex through the coupled SINRs and is handled by successive convex approximation on the fixed-direction parameterization \eqref{eq:beam-directions}. Each transmitter solves it over \emph{its own neighborhood only}, so the cost is $\mathcal{O}(|\U_j(t)|^3)$ per iteration. If \eqref{eq:refresh-in-opt} is infeasible for the scheduled set, the scheduler shrinks $\U_j(t)$, which lowers both $R_j$ and the number of common-rate constraints, or raises $B_c$.


\subsection{Reversible Reliability-Aware Mixing}
\label{ssec:mixing}
Let
\begin{align}
    \Eset_t\triangleq\{(j,k): j\in\Rset_k(t)\ \text{and}\ k\in\Rset_j(t)\}
    \label{eq:symmetric-graph}
\end{align}
be the links used in both directions in round~$t$, and let $\deg_k(t) \triangleq
\big|\{j\in\V\setminus\{k\}:(j,k)\in\Eset_t\}\big|$ denote the number of reciprocal neighbors of device~$k$. Each receiver forms an estimate of its own reconstruction error,
\begin{align}
    \widehat m_{j,k}^{(t)}
    \triangleq
    d\,q_{j,k}^{(t)}\sigma_Q^2
    +
    \beta_{j,k}^{(t)}\widehat A_{j,k}^{(t)},
    \label{eq:mse-estimate}
\end{align}
with $\widehat A_{j,k}^{(t)}$ the receiver-side counterpart of \eqref{eq:A-definition}, formed from the locally known ages and the observed movement of the stored copy, and $\beta_{j,k}^{(t)}$ from \eqref{eq:beta-def}. The endpoints exchange the scalar $\kappa_{j,k}^{(t)}\triangleq(1+\widehat m_{j,k}^{(t)}/m_0)^{-1}\in(0,1]$ and set
\begin{align}
    \chi_{jk}^{(t)}\triangleq\min\big\{\kappa_{j,k}^{(t)},\kappa_{k,j}^{(t)}\big\}
    =\chi_{kj}^{(t)}.
    \label{eq:edge-score}
\end{align}
For $(j,k)\in\Eset_t$, the weights are
\begin{align}
    w_{k,j}^{(t)} &= \frac{\chi_{jk}^{(t)}}{p_k} \cdot \frac{\min\{p_j,p_k\}}{1+\max\{\deg_k(t),\deg_j(t)\}},
    \label{eq:mh-weights}\\
    w_{k,k}^{(t)} &= 1-\sum_{j:(j,k)\in\Eset_t}w_{k,j}^{(t)},
    \label{eq:mh-selfweight}
\end{align}
and $w_{k,j}^{(t)}=0$ otherwise. A neighbor model carries more weight when it arrives more completely and with fresher coordinates.

\begin{lemma}[Mixing validity and contraction]
\label{lem:mixing}
The weights \eqref{eq:mh-weights} and \eqref{eq:mh-selfweight} satisfy $w_{k,j}^{(t)}\geq0$, $w_{k,k}^{(t)}>0$, $\sum_j w_{k,j}^{(t)}=1$, and the detailed-balance identity \eqref{eq:detailed-balance}, so \eqref{eq:p-invariance} holds. Moreover, for any $\{\bm x_k\}_{k=1}^K$ with $\bar{\bm x}=\sum_kp_k\bm x_k$ and $\bm x_k'=\sum_jw_{k,j}^{(t)}\bm x_j$,
\begin{align}
    \sum_{k}p_k\|\bm x_k'-\bar{\bm x}\|_2^2
    \leq
    \lambda_t^2\sum_{k}p_k\|\bm x_k-\bar{\bm x}\|_2^2,
    \label{eq:contraction}
\end{align}
where $\lambda_t\triangleq\max\{|\lambda_2(W^{(t)})|,|\lambda_K(W^{(t)})|\}$ and $\lambda_t<1$ whenever $(\V,\Eset_t)$ is connected.
\end{lemma}

\begin{proof}[Proof sketch]
Nonnegativity and $w_{k,k}^{(t)}>0$ follow from $\chi_{jk}^{(t)}\in(0,1]$ and $\min\{p_j,p_k\}\leq p_k$, which make the off-diagonal row sum strictly smaller than one. Multiplying \eqref{eq:mh-weights} by $p_k$ gives
\begin{align}
p_k w_{k,j}^{(t)}=\frac{\chi_{jk}^{(t)}\min\{p_j,p_k\}}{1+\max\{\deg_k(t),\deg_j(t)\}},
\end{align}
which is symmetric in $(j,k)$ since $\chi_{jk}^{(t)}=\chi_{kj}^{(t)}$. Thus, \eqref{eq:detailed-balance} holds, and summing over $k$ gives $\bm p^\top W^{(t)}=\bm p^\top$. Detailed balance also makes $P^{1/2}W^{(t)}P^{-1/2}$ symmetric, where $P=\operatorname{diag}(\bm p)$. Hence, its eigenvalues are real, and its spectral norm on the subspace orthogonal to $P^{1/2}\bm 1$ is $\lambda_t$, which yields \eqref{eq:contraction}. Connectivity and positive self-weights imply $\lambda_t<1$. 
\end{proof}

Thus, the proposed weights preserve the data-weighted network average while assigning less influence to incomplete or stale neighbor models. Moreover, the symmetry of $\varsigma_{jk}^{(t)}$ makes the same edge weight available at both endpoints after the scalar reliability exchange in \eqref{eq:edge-score}, so it can also be used in \eqref{eq:common-score} and \eqref{eq:private-score} without additional signalling.

\section{Convergence Analysis}
\label{sec:convergence}

\subsection{Assumptions}

Let $\{\Fcal_t\}_{t\geq 0}$ denote the filtration generated by all randomness up to and including the local-update phase of round~$t$. Then $\{\bm\psi_k^{(t)}\}_{k=1}^K$ is $\Fcal_t$-measurable, whereas the round-$t$ channel realizations and the resulting mixing matrix $W^{(t)}$ remain conditionally random given $\Fcal_t$. We make the following standard assumptions from FL and DFL literature~\cite{Zehtabi-INFOCOM26-DFL,Li-TCOM2024-ImperfectDFL,dinh2026pfae}:

\begin{assumption}[Smoothness]
\label{as:smooth}
Each $F_k$ is $L$-smooth, and $F(\bm\theta)\geq F^\star>-\infty$ for all $\bm\theta$.
\end{assumption}

\begin{assumption}[Stochastic gradients]
\label{as:grad}
For all $k$ and $\bm\theta$, $\E[\nabla F_k(\bm\theta;\beta)]=\nabla F_k(\bm\theta)$, $\E\|\nabla F_k(\bm\theta;\beta)-\nabla F_k(\bm\theta)\|_2^2\leq\sigma_g^2$, and $\E\|\nabla F_k(\bm\theta;\beta)\|_2^2\leq G^2$.
\end{assumption}

\begin{assumption}[Per-round connectivity and contraction]
\label{as:connectivity}
For every $t$ the reciprocal reception graph $(\V,\Eset_t)$ is connected, and there is $\lambda\in[0,1)$ with $\E[\lambda_t^2\mid\Fcal_t]\leq\lambda^2$.
\end{assumption}

\begin{assumption}[Scheduling regularity]
\label{as:schedule}
There is an integer $H\geq1$ such that every edge $(j,k)\in\Eset$ satisfies $j\in\A_s$ and $k\in\U_j(s)$ for at least one $s$ in every window of $H$ consecutive rounds.
\end{assumption}

\begin{lemma}[Weight regularity]
\label{lem:weights}
Suppose the reconstruction-error estimate is clipped to $[0,\bar m]$ before forming $\kappa_{j,k}^{(t)}$, and let $\deg_{\max}$ denote the maximum graph degree. Then, for every edge used in round $t$,
\begin{align}
    \varsigma_{j,k}^{(t)} \leq c_w\widehat{\varsigma}_{j,k}^{(t)}, \qquad
    c_w\triangleq
    \frac{(1+\bar m/m_0)(1+\deg_{\max})}{2}.
    \label{eq:weight-regularity}
\end{align}
\end{lemma}

\begin{proof}[Proof sketch]
The clipping rule gives $\chi_{j,k}^{(t)}\in[(1+\bar m/m_0)^{-1},1]$. Moreover, for every active edge, $1\leq\max\{\deg_j(t),\deg_k(t)\}\leq\deg_{\max}$. Applying these bounds to \eqref{eq:mh-weights} for the current and most recently available edge weights gives \eqref{eq:weight-regularity}.
\end{proof}


Assumption~\ref{as:grad} adds the second-moment bound $\E\|\nabla F_k(\bm\theta;\beta)\|_2^2\leq G^2$ to the usual variance bound, which is what closes the age-dependent drift term. Assumption~\ref{as:connectivity} conditions on $\Fcal_t$ because the reception graph and the weights depend on the model states through the priorities \eqref{eq:alpha-derived}; without conditioning, $\lambda_t$ and $\Dcal_\psi^{(t)}$ cannot be decoupled. Bounded staleness follows from Lemma~\ref{lem:refresh} with $B=HB_c$.

\begin{remark}
\label{rem:connectivity}
Assumptions~\ref{as:connectivity} and \ref{as:schedule} are compatible. The reciprocal graph $\Eset_t$ must be connected in every round, although individual edges may remain idle for up to $H-1$ rounds because different edge subsets can maintain connectivity over time. The scheduler must ensure that the links used for mixing are bidirectional in the same round; unidirectional receptions are not included in $W^{(t)}$.
\end{remark}


\subsection{Reconstruction Error and Convergence}
Let $\Delta_j^{(t)}\triangleq\E\|\bm\psi_j^{(t)}-\bm\psi_j^{(t-1)}\|_2^2$, $\bar\Delta^{(t)}\triangleq\sum_jp_j\Delta_j^{(t)}$, $\Dcal_\psi^{(t)}\triangleq\sum_kp_k\|\bm\psi_k^{(t)}-\bar{\bm\psi}^{(t)}\|_2^2$. Define the weighted residual shortfall
\begin{align}
    \bar\mu\triangleq\sup_t\ \max_{j\in\A_t}\
    \frac{\sum_{k\in\U_j(t)}\varsigma_{jk}^{(t)}\beta_{j,k}^{(t)}}{\sum_{k\in\U_j(t)}\varsigma_{jk}^{(t)}}
    \ \in[0,1],
    \label{eq:mubar}
\end{align}
the mixing-weighted average over each neighborhood of the fraction of non-common coordinates a receiver still misses. Unlike a worst-link quantity, $\bar\mu$ decreases whenever any private rate increases, and $\bar\mu=0$ when the common and private streams together cover the model for every scheduled receiver.




\begin{lemma}[Reconstruction error]
\label{lem:reconstruction}
Under Lemmas~\ref{lem:selection} and \ref{lem:refresh}, for every $j\in\A_t$ and $k\in\U_j(t)$,
\begin{align}
    \E\big\|\bm r_{j,k}^{(t)}\big\|_2^2 \leq 2d\sigma_Q^2+2\beta_{j,k}^{(t)}A_{j,k}^{(t)},
    \label{eq:reconstruction-bound}
\end{align}
where
\begin{align}
    A_{j,k}^{(t)}\triangleq a_{j,k}^{\max}(t)\sum_{s=(t-B+1)_+}^{t}\Delta_j^{(s)},
    \label{eq:A-definition}
\end{align}
with $a_{j,k}^{\max}(t)\triangleq\max_i\big\{t-\zeta_{j,k,i}(t)\big\}\leq B$.
\end{lemma}

\begin{figure*}[ht]
    \centering
    \begin{subfigure}{0.3\textwidth}
        \centering
        \includegraphics[width=\columnwidth]{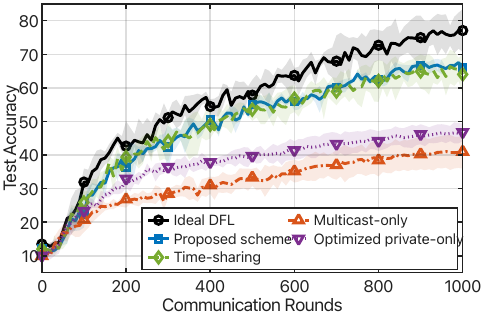}
        \caption{$70/30$ split.}
        \label{fig:acc-7030}
    \end{subfigure}
    \hfill
    \begin{subfigure}{0.3\textwidth}
        \centering
        \includegraphics[width=\columnwidth]{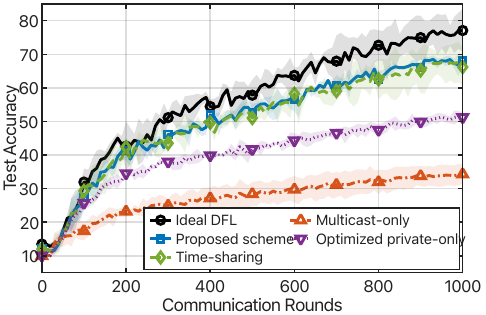}
        \caption{$50/50$ split.}
        \label{fig:acc-5050}
    \end{subfigure}
    \hfill
    \begin{subfigure}{0.26\textwidth}
        \centering
        \includegraphics[width=\columnwidth]{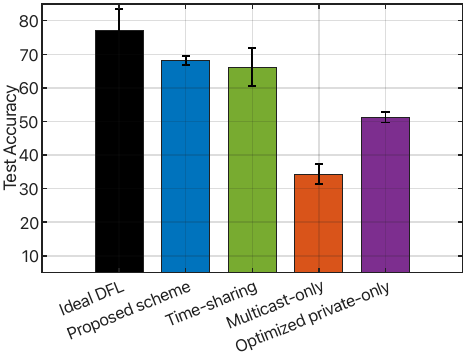}
        \caption{Final accuracy under $50/50$ split.}
        \label{fig:final-5050}
    \end{subfigure}
    \caption{Learning performance of the proposed scheme and considered benchmarks. Curves and bars show the mean, while shaded regions and error bars indicate one standard deviation over three seeds.}
    \label{fig:test-acc}
    \vspace{-1.2em}
\end{figure*}

\begin{proof}[Proof sketch]
For each missing coordinate $i$, telescoping the model displacement from its last refresh time and applying the Cauchy--Schwarz inequality give
\begin{align}
    \big|&\psi_{j,i}^{(t)}-\psi_{j,i}^{(\zeta_{j,k,i}(t))}\big|^2 \leq \big(t-\zeta_{j,k,i}(t)\big)\notag\\
    &\sum_{s=\zeta_{j,k,i}(t)+1}^{t}\big|\psi_{j,i}^{(s)}-\psi_{j,i}^{(s-1)}\big|^2=g_{j,k,i}^{(t)}.
\end{align}
Lemma~\ref{lem:selection} bounds the drift over the missing coordinates by $\beta_{j,k}^{(t)}\sum_i\E[g_{j,k,i}^{(t)}]$, while Lemma~\ref{lem:refresh} and the definition of $\Delta_j^{(s)}$ give $\sum_i\E[g_{j,k,i}^{(t)}]\leq A_{j,k}^{(t)}$. The quantization errors on the received coordinates and the stored missing coordinates are jointly bounded by $2d\sigma_Q^2$, which proves \eqref{eq:reconstruction-bound}.
\end{proof}

The two factors on the right of \eqref{eq:reconstruction-bound} are the two levers the transmitter has. The rate allocation sets $\beta_{j,k}^{(t)}$, and the refresh reservation caps $a_{j,k}^{\max}(t)$ and hence $A_{j,k}^{(t)}$.

The aggregate communication error entering the mixing step is
\begin{align}
    \mathcal{E}_{\rm comm}^{(t)} &\triangleq \sum_{k=1}^{K}p_k \sum_{j\in\Rset_k(t)} w_{k,j}^{(t)} \E\big\|\bm r_{j,k}^{(t)}\big\|_2^2 \notag\\
    &=\sum_{j\in\A_t}\sum_{k\in\U_j(t)}\varsigma_{jk}^{(t)}\E\big\|\bm r_{j,k}^{(t)}\big\|_2^2,
    \label{eq:aggregate-comm-error}
\end{align}
the second form following from~\eqref{eq:detailed-balance}.

\begin{theorem}[Nonconvex convergence]
\label{thm:nonconvex}
Let Assumptions~\ref{as:smooth}--\ref{as:schedule} hold and let $\eta\leq1/(8L\tau)$. Suppose $8c_w\bar\mu B^2<1$ and define the stability margin
\begin{align}
    \kappa\triangleq1-\frac{128c_w\bar\mu B^2 (1+\lambda^2)}{\big(1-8c_w\bar\mu B^2\big)\big(1-\widetilde{\lambda}\big)\big(1-\lambda^2\big)},
    \label{eq:stability-margin}
\end{align}
where $\widetilde{\lambda} \triangleq \frac{1+\lambda^2}{2}$. If $\kappa>0$, then
\begin{align}
    \frac{1}{T}&\sum_{t=0}^{T-1}\E\big\|\nabla F(\bar{\bm\theta}^{(t)})\big\|_2^2
    \leq \mathcal{O}\Bigg(\frac{F(\bar{\bm\theta}^{(0)})-F^\star}{\eta\tau T}+\eta L\sigma_g^2 \notag\\
    &+\frac{d\sigma_Q^2}{\kappa\eta^2\tau^2}+\frac{\eta^2\tau^2L^2G^2+dL^2\sigma_Q^2+c_w\bar\mu B^2G^2}{\kappa(1-\lambda^2)^2}\Bigg).
    \label{eq:main-convergence}
\end{align}
\end{theorem}

\begin{proof}
Please see Appendix~\ref{app:proof-nonconvex} for a proof sketch. The full proof is omitted due to space limitations.    
\end{proof}



\begin{remark}
    The condition $8c_w\bar\mu B^2<1$ ensures that the communication error recursion is stable before its decoupling with network disagreement is considered, while $\kappa >0$ additionally accounts for the graph contraction. 
\end{remark}



\section{Numerical Experiments}
\label{sec:numerics}

\subsection{Simulation Setup}
We evaluate the proposed scheme on CIFAR-10~\cite{krizhevsky2009learning} using ResNet-20~\cite{He_2016_CVPR}. The network consists of $K=20$ devices connected through a reciprocal ring. We consider a non-i.i.d.\ data distribution across devices. Here, $M_j=8$ for all devices, $T=1000$, $\tau=5$, batch size is $64$, initial learning rate $0.05$. Each coordinate is represented using $b=16$ bits. Weak and strong links have average SNRs of $5$ and $20$ dB, respectively, while the common and private rates are $R_c=2$ and $R_p=4$ bits/channel use. We consider two coordinate-budget configurations: $(m_{j,c}^{(t)},m_{j,k}^{(t)})=(0.7d,0.3d)$ and $(0.5d,0.5d)$, referred to as the $70/30$ and $50/50$ common/private coordinate splits.

\subsection{Results}

We compare the proposed scheme against four benchmarks. \emph{Ideal DFL} assumes perfect mixing with all coordinates available at every scheduled device and noiseless communication, serving as an upper bound. \emph{Time-sharing} delivers the common coordinates by broadcast and each device's remaining coordinates over orthogonal time slots, depending on their coherence intervals. \emph{Multicast-only} transmits a single common stream, over the time-frequency window in which all scheduled receivers have fresh CSI, at the rate supported by the weakest receiver. \emph{Optimized private-only} transmits only superposed private streams with power optimization. The proposed scheme jointly transmits the common and private streams with learning-aware selection, optimization, and reversible reliability-aware mixing.

Fig.~\ref{fig:test-acc} compares the learning performance. For both splits, the proposed scheme remains closest to Ideal DFL and achieves the highest accuracy among the practical schemes. Time-sharing also delivers both coordinate subsets but performs slightly worse. Multicast-only and private-only saturate at lower accuracies because fixed portions of the model remain stale. Fig.~\ref{fig:test-acc}(c) confirms the same ordering after $1000$ rounds.

\begin{figure}[!t]
    \centering
    \begin{subfigure}[t]{0.47\linewidth}
        \centering
        \includegraphics[width=\linewidth]{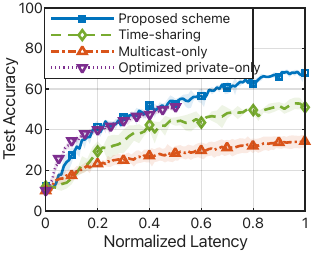}
        \caption{Accuracy versus normalized cost.}
        \label{fig:acc_latency}
    \end{subfigure}
    \hfill
    \begin{subfigure}[t]{0.5\linewidth}
        \centering
        \includegraphics[width=\linewidth]{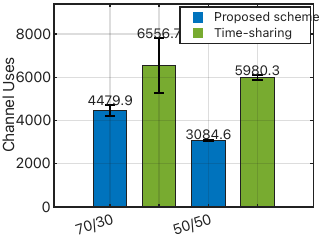}
        \caption{Cost at $65\%$ accuracy.}
        \label{fig:channel-use}
    \end{subfigure}
    \caption{Communication efficiency of the proposed scheme.}
    \label{fig:latency-results}
    \vspace{-1.2em}
\end{figure}

Fig.~\ref{fig:latency-results} compares communication efficiency. In Fig.~\ref{fig:latency-results}(a), cumulative channel uses are normalized by the final proposed scheme budget. Private-only is initially efficient but cannot attain high accuracy, while time-sharing incurs additional orthogonal private transmissions. Fig.~\ref{fig:latency-results}(b) shows that the proposed scheme reduces the channel use cost required to reach $65\%$ accuracy. The proposed scheme saves approximately $31.7\%$ and $48.4\%$ in the communication channel uses respectively under $70/30$ and $50/50$ coordinate allocations.

\section{Conclusion}
\label{sec:conclusion}
This paper proposed a learning-aware rate splitting framework for practical wireless DFL over heterogeneous communication graphs. Due to mismatched coherence conditions, channel qualities, and CSI reliability, different neighbors support different reliable payloads; consequently, only a common subset of model coordinates can be delivered to all receivers, while the remaining receiver-specific coordinates become missing or stale. The proposed scheme addresses this limitation through neighborhood-wide common transmission, receiver-specific private refinements, a rotating reservation that limits coordinate staleness, and reversible mixing that preserves the data-weighted network average. The convergence analysis characterizes the effects of quantization, missing coordinates, refresh delay, and graph connectivity. Numerical results demonstrate improved learning performance and up to $48.4\%$ lower channel use cost than time-sharing, highlighting the effectiveness of the proposed framework under heterogeneous wireless conditions.

\appendices

\section{Proof Sketch of Theorem~\ref{thm:nonconvex}}
\label{app:proof-nonconvex}

Define $a\triangleq c_w\bar\mu B^2$, $\delta\triangleq1-8a$, $\widetilde{\lambda}\triangleq\frac{1+\lambda^2}{2}$, and $g_\lambda\triangleq1-\lambda^2$. Further, let $S_E\triangleq\sum_{t=0}^{T-1}\E\big[\mathcal{E}_{\rm comm}^{(t)}\big]$, $S_D\triangleq\sum_{t=0}^{T-1}\E\big[\Dcal^{(t)}\big]$, $S_{D_\psi}\triangleq\sum_{t=0}^{T-1}\E\big[\Dcal_\psi^{(t)}\big]$.

For each device $k$, define its local-training displacement and its communication perturbation as $\bm u_k^{(t)}\triangleq\bm\psi_k^{(t)}-\bm\theta_k^{(t)}=-\eta\sum_{\ell=0}^{\tau-1}\bm g_{k,\ell}^{(t)}$ and $e_k^{(t)}\triangleq\sum_{j\in\Rset_k(t)}w_{k,j}^{(t)}\bm r_{j,k}^{(t)}$, respectively. Assumption~\ref{as:grad}, Jensen's inequality, and row stochasticity give $\sum_kp_k\E\|\bm u_k^{(t)}\|_2^2\leq\tau^2\eta^2G^2$ and $\sum_kp_k\E\|\bm e_k^{(t)}\|_2^2\leq\mathcal{E}_{\rm comm}^{(t)}$.

\emph{1) Displacement:} Decomposing the differences between two consecutive post-local-update models into the local training, mixing, and reconstruction error components, and using Lemma~\ref{lem:mixing}, yields
\begin{align}
    \bar\Delta^{(t)}\leq2\tau^2\eta^2G^2+4\mathcal{E}_{\rm comm}^{(t-1)}+16\Dcal_\psi^{(t-1)}.
    \label{eq:app-displacement}
\end{align}
Similarly, comparison with the weighted pre-training average gives
\begin{align}
    S_{D_\psi}\leq2S_D+2T\tau^2\eta^2G^2.
    \label{eq:app-summed-Dpsi}
\end{align}

\emph{2) Communication error:} Lemma~\ref{lem:reconstruction}, the weight-regularity bound, the definition of $\bar\mu$, and $a_{j,k}^{\max}(t) \leq B$ imply
\begin{align}
    \mathcal{E}_{\rm comm}^{(t)}&\leq2d\sigma_Q^2+4c_w\bar\mu B^2\tau^2\eta^2G^2+8c_w\bar\mu B\sum_{s=(t-B)_+}^{t-1}\mathcal{E}_{\rm comm}^{(s)}\notag \\
    &+32c_w\bar\mu B\sum_{s=(t-B)_+}^{t-1}\Dcal_\psi^{(s)}.
    \label{eq:app-comm-recursion}
\end{align}
When summed over $t$, every term in a $B$-round window is counted at most $B$ times. Using \eqref{eq:app-summed-Dpsi}, we obtain
\begin{align}
    S_E\leq\frac{TC_Q+64aS_D}{\delta},\qquad C_Q\triangleq2d\sigma_Q^2+68a\tau^2\eta^2G^2.
    \label{eq:app-summed-comm}
\end{align}

\emph{3) Disagreement:} Detailed balance and Lemma~\ref{lem:mixing}, followed by the weighted Young inequality, give
\begin{align}
    \E[\Dcal^{(t+1)}]
\leq&
\widetilde{\lambda}\E[\Dcal^{(t)}]
+\frac{2(1+\lambda^2)}{1-\lambda^2}
\left(
\tau^2\eta^2G^2+
\E[\mathcal{E}_{\rm comm}^{(t)}]
\right).
    \label{eq:app-disagreement}
\end{align}
Summing and substituting \eqref{eq:app-summed-comm} yield
\begin{align}
    (1-\widetilde{\lambda})\kappa S_D\leq\Dcal^{(0)}+\frac{T\tau^2\eta^2G^2}{1-\widetilde{\lambda}}+\frac{2TC_Q}{\delta(1-\lambda^2)},
    \label{eq:app-coupled}
\end{align}
where $\kappa\triangleq1-\frac{128a (1+\lambda^2)}{\delta(1-\widetilde{\lambda})(1-\lambda^2)}$. Under common initialization, $\Dcal^{(0)}=0$. Since $1-\widetilde{\lambda}=(1-\lambda^2)/2$, we have
\begin{align}
    \frac{S_D}{T}=\mathcal{O}\left(\frac{\tau^2\eta^2G^2+d\sigma_Q^2}{\kappa(1-\lambda^2)^2}\right),
    \label{eq:app-SD-order}
\end{align}
and \eqref{eq:app-summed-comm} consequently gives
\begin{align}
    \frac{S_E}{T}=\mathcal{O}\left(d\sigma_Q^2+a\tau^2\eta^2G^2+\frac{a(\tau^2\eta^2G^2+d\sigma_Q^2)}{\kappa(1-\lambda^2)^2}\right).
    \label{eq:app-SE-order}
\end{align}

\emph{4) Descent:} Because $\bm p^\top W^{(t)}=\bm p^\top$, the weighted network average evolves as $\bar{\bm\theta}^{(t+1)}=\bar{\bm\theta}^{(t)}+\bar{\bm u}^{(t)}-\bar{\bm e}^{(t)}$. Smoothness, unbiased stochastic gradients, Young's inequality, and $\eta\leq1/(8L\tau)$ then give
\begin{align}
    \E & [F(\bar{\bm\theta}^{(t+1)})]\leq\E [F(\bar{\bm\theta}^{(t)})]-\frac{\eta\tau}{4}\E\big\|\nabla F(\bar{\bm\theta}^{(t)})\big\|_2^2\notag\\
    &+C_1\eta\tau L^2\E[\Dcal^{(t)}]+C_2\eta^3\tau^3L^2G^2+C_3\eta^2\tau L\sigma_g^2\notag \\
    &+\left(\frac{2}{\eta\tau}+L\right)\E[\mathcal{E}_{\rm comm}^{(t)}].
    \label{eq:app-descent}
\end{align}
Summing \eqref{eq:app-descent}, telescoping the objective values, and substituting \eqref{eq:app-SD-order} and \eqref{eq:app-SE-order} give \eqref{eq:main-convergence}. In the last step, $\eta\tau L\leq1/8$ implies $L/(\eta\tau)\leq1/(8\eta^2\tau^2)$, while $\kappa>0$ controls the mixed communication-disagreement terms. This completes the proof.

\balance
\bibliographystyle{IEEEtran}
\bibliography{IEEEabrv,ref}

\end{document}